\documentclass[Royal,times]{sagej}
\usepackage[T1]{fontenc}
\usepackage{siunitx}
\usepackage[authordate,backend=biber,natbib,doi=true,isbn=false]{biblatex-chicago}
\usepackage[hidelinks]{hyperref}
\usepackage[pagewise]{lineno}
\newcommand{\AggBaseRtf}{0.36}

\newcommand{\AggBinTenRtf}{0.70}
\newcommand{\AggHalfKmRtf}{0.27}
\newcommand{\AggMatched}{41--89\%}
\newcommand{\AggOnsets}{122--483}
\newcommand{\AggTwoKmRtf}{0.52}
\newcommand{\AoneWejoBias}{0.04--0.12}

\newcommand{\BayGwnRec}{0.368--0.391}

\newcommand{\BayStidRec}{0.384--0.392}

\newcommand{\BayUnres}{0.0\%}
\newcommand{\Budget}{0.1}
\newcommand{\CaolAgree}{0.11}
\newcommand{\CaolMap}{571}

\newcommand{\CaolTruth}{161}
\newcommand{\CluFiftyBoth}{164.6}
\newcommand{\CluTenKeep}{17.5}
\newcommand{\CluTenSd}{6.1}
\newcommand{\CluTenValid}{0.119}

\newcommand{\CondSustained}{258}
\newcommand{\CondSustainedPct}{97\%}
\newcommand{\CplSmokeHthreeR}{0.05}
\newcommand{\CplSmokeP}{0.71}
\newcommand{\CplSmokeR}{0.36}
\newcommand{\DeployCtrlDiff}{39}
\newcommand{\DeploySeeds}{40}

\newcommand{\ExpSparseAll}{57\%}
\newcommand{\ExpSparseWk}{24\%}
\newcommand{\ExpSustainedAll}{23\%}
\newcommand{\ExpSustainedWk}{44\%}
\newcommand{\FixRefFour}{33}
\newcommand{\FixRefOne}{52}
\newcommand{\FixRefRec}{0.10}
\newcommand{\FrMetrTwentyfiveCplP}{0.61}
\newcommand{\FrMetrTwentyfiveCplR}{0.28}
\newcommand{\FrMetrTwentyfiveHoneP}{0.70}
\newcommand{\FrMetrTwentyfiveHoneR}{0.17}
\newcommand{\FrMetrTwentyfiveHthreeP}{0.84}
\newcommand{\FrMetrTwentyfiveHthreeR}{0.02}
\newcommand{\FullHthreeP}{0.76--0.78}
\newcommand{\FullHthreeR}{0.28--0.34}
\newcommand{\JbMed}{17}

\newcommand{\LaGwnFa}{0.108--0.121}
\newcommand{\LaGwnRec}{0.291--0.323}
\newcommand{\LaOpp}{1248}

\newcommand{\LaStidRec}{0.226--0.244}

\newcommand{\LaUnres}{2.6\%}

\newcommand{\MethodEvalCells}{30}

\newcommand{\MoneCells}{24 of 30}
\newcommand{\MoneDistinct}{18 of 24}
\newcommand{\MoneDupCells}{4}
\newcommand{\MoneFailCells}{6}
\newcommand{\MoneFullCells}{2}
\newcommand{\MoneLoopMae}{0.003--0.016}
\newcommand{\MoneLoopSlope}{0.95--1.07}
\newcommand{\MoneSthreeSlope}{0.38--0.75}
\newcommand{\MoneSthreeWejoMae}{0.12}
\newcommand{\MoneWejoMae}{0.065--0.089}
\newcommand{\MtwoAddInBand}{4}
\newcommand{\MtwoAddRatio}{0.53--0.93}
\newcommand{\MtwoFlipFail}{29}
\newcommand{\NativeExtraRange}{8--15\%}
\newcommand{\NativeExtraSurv}{18--25\%}
\newcommand{\NativeOppFifty}{33--43}
\newcommand{\NativeOppTwentyfive}{13--26}
\newcommand{\NullNaiveBias}{0.10--0.22}
\newcommand{\NullOracleBias}{$-$0.035 to +0.052}

\newcommand{\PlantCplR}{0.98}
\newcommand{\PlantHthreeR}{0.58}
\newcommand{\RanFortysevenBoth}{170.9}
\newcommand{\RanThirteenKeep}{4.4}
\newcommand{\RanThirteenSd}{1.8}
\newcommand{\RankCtwentyfive}{37\%}
\newcommand{\RankCtwentyfiveSd}{20\%}
\newcommand{\RankHalves}{9}
\newcommand{\RankRfifty}{87\%}
\newcommand{\RankRtwentyfive}{61\%}
\newcommand{\RecoveredRange}{0.1--1.6}
\newcommand{\RfiftyKeepBoth}{67\%}
\newcommand{\RfiftyLostBoth}{18\%}
\newcommand{\RfiftyLostMask}{18.2\%}

\newcommand{\RfiftyUnmatched}{38.8}
\newcommand{\RhoJourneysMask}{0.65--0.81}

\newcommand{\RtwentyfiveLostBoth}{63\%}

\newcommand{\RtwentyfiveUnmatched}{22.5}
\newcommand{\SensRef}{501}
\newcommand{\TerHighRtwentyfive}{71\%}
\newcommand{\TerLowRtwentyfive}{5\%}
\newcommand{\ThinRef}{265}
\newcommand{\WBoundary}{236}

\newcommand{\WDays}{17.1}

\newcommand{\WGwnFa}{0.086}

\newcommand{\WGwnProfDF}{+0.029}
\newcommand{\WGwnProfDFCI}{[0.000, 0.060]}
\newcommand{\WGwnProfDR}{+0.050}
\newcommand{\WGwnProfDRCI}{[0.008, 0.107]}
\newcommand{\WGwnRec}{0.122}
\newcommand{\WGwnRecCI}{[0.092, 0.168]}

\newcommand{\WLeadFifteenMax}{0.083}

\newcommand{\WLongLeadShare}{38.2\%}

\newcommand{\WNotWarnShare}{46.2\%}
\newcommand{\WNotWarnable}{166}
\newcommand{\WOnsetsDev}{265}

\newcommand{\WOnsetsTest}{359}

\newcommand{\WOppLeadFifteen}{137}
\newcommand{\WOppPerDay}{17}
\newcommand{\WOppTotal}{193}

\newcommand{\WProfileRec}{0.073}
\newcommand{\WShortOnly}{56}
\newcommand{\WShortOnlyShare}{15.6\%}

\newcommand{\WStidRec}{0.090}

\newcommand{\WUnres}{22.7--24.5\%}
\newcommand{\WUnresPooled}{23.9\%}
\newcommand{\WWarnShare}{54\%}
\newcommand{\WWeekdays}{11.1}
\newcommand{\WorkAlertsAll}{1.5--12.9}
\newcommand{\WorkAlertsMain}{7.3--12.9}

\newcommand{\WorkLinked}{0.31--0.39}
\newcommand{\WorkMergeCut}{17--23\%}
\newcommand{\WorkRatioMin}{4}


\newcommand{\ind}{\mathbf{1}}
\def\journalname{Preprint submitted to Transportation Research Record}

\runninghead{Islam and Ke}

\begin{document}

\title{What Connected-Vehicle Data Can and Cannot Verify about Congestion-Onset Warnings}
\author{Md Zabirul Islam\affilnum{1} and Ruimin Ke\affilnum{2}}
\affiliation{\affilnum{1}Department of Computer Science, Rensselaer Polytechnic Institute, Troy, NY 12180, USA; islamm11@rpi.edu\\
\affilnum{2}Department of Civil and Environmental Engineering, Rensselaer Polytechnic Institute, Troy, NY 12180, USA; ker@rpi.edu}
\corrauth{Md Zabirul Islam, Department of Computer Science, Rensselaer Polytechnic Institute, Troy, NY 12180, USA}
\email{islamm11@rpi.edu}

\begin{abstract}
\noindent\textbf{Objectives.} Connected-vehicle trajectories are proposed for congestion early warning, but the onset labels that score warnings come from the same sparse journeys. This paper measured how observation loss changes which onsets are labelled and which warning opportunities can be scored.
\textbf{Methods.} One persistent-onset rule and one frozen warning protocol were applied to two California loop-detector networks and to 412 virtual detectors built from Wejo connected-vehicle journeys on three El Paso freeways. Policies were calibrated to \Budget{} false alarms per observable sensor-day and read once on test data. Journey thinning, aggregation variants, simulated journeys on the loop networks and three pre-registered corrections tested how labels respond to loss.
\textbf{Findings.} On Wejo, \WUnresPooled{} of history-eligible warning origins lacked a complete outcome for scoring, against at most \LaUnres{} on the loops. Of \WOnsetsTest{} constructed Wejo test onsets, \WOppTotal{} had a scorable warning opportunity; under retrospective eligibility the highest pooled recall was \WGwnRec{} at \WGwnFa{} realised false alarms per observable sensor-day. Re-estimating speeds from thinned journeys removed a further \NativeExtraSurv{} of the mask-surviving onsets and added unmatched ones. On Wejo journeys, a journey-count model predicted the survival of reference onsets under masking (mean absolute error \MoneWejoMae) but failed under simulated state-dependent loss, and three pre-registered corrections failed their checks. At Wejo-like simulated journey counts, the base label rule kept \FullHthreeR{} of loop-reference onsets; this conditional result does not estimate Wejo event coverage.
\textbf{Conclusions and Novelty.} Warning recall measured against connected-vehicle labels describes a selected, observation-dependent set of onsets, not verified performance against all congestion onsets. Event accounting and controlled thinning separated the label effects of masked bins and re-estimated speeds.
\textbf{Contributions to Practice/Policy.} Agencies evaluating connected-vehicle warnings should report unresolved exposure, the chain from onsets to scorable opportunities, the label and aggregation rules, and predicted count-based onset survival alongside recall.
\end{abstract}


\maketitle

\section{Introduction}
\label{sec:intro}

Connected-vehicle (CV) trajectory data now cover freeways that have no fixed detectors, and agencies ask whether these data can warn of congestion before it forms. A warning system is scored against onset labels. On a CV network those labels are computed from the same journeys that feed the system. When few vehicles pass a segment, the speed estimate is noisy or missing, and an onset may not be labelled at all. Measured recall can then differ from recall on physical events, because the observed reference population is selected. A low score can reflect a poor model, or a label that the sparse data produced or missed. CV studies have validated coverage, speed bias, latency and event detection against fixed sensors \citep{kandiboina2023efficacy,dimitrijevic2022coverage,annimalla2026necessity}, but they have not measured how observation loss shapes the onset labels against which warnings are scored.

This paper tests one claim. Observation loss changes both which congestion onsets enter the reference labels and which warning opportunities can be resolved. Warning recall measured against CV-derived labels therefore describes performance on a selected, observation-dependent set of onsets, not verified performance against all physical onsets. We apply one persistent-onset definition and one frozen warning protocol to two loop-detector networks and to 412 virtual detectors built from Wejo CV journeys on three El Paso freeway corridors, and we measure the size of each selection step.

The evidence comes in four parts. First, an event-level account follows the Wejo test onsets to the warning opportunities that can be scored, and measures the share of history-eligible origins without a complete outcome. Second, frozen warning policies are scored on loops and on Wejo under the same rules. Third, controlled journey thinning separates loss of valid bins from re-estimated speeds, and aggregation variants show how much the label set depends on design choices. Fourth, simulated journeys on the loop networks, where reference onsets come from the loop speeds, test whether onset observability can be predicted, how thinned labels bias recall, and how well the base label rule recovers loop-reference onsets. The Results follow this order, and the Discussion turns these results into a reporting checklist and states the limits of the evidence.

Some of the label effects follow from the onset rule itself: an onset needs unbroken valid bins, so masking bins can only remove onsets. The contribution is the measured size of these effects on a real CV network, the extra change caused by re-estimated speeds, and the effect of the spatial pattern of loss and of aggregation. The loop and CV networks differ in city, period and sensor, so we compare their evaluation targets, not the value of the data sources.

\section{Literature Review}
\label{sec:related}

\paragraph{Connected-Vehicle Data Coverage and Quality.}
Probe studies have long asked how much data a traffic information system needs. In the Mobile Century experiment, \citet{herrera2010mobile} found that 2--3\% of equipped drivers gave accurate flow speeds, and \citet{patire2015gps} showed that the amount needed depends on the sampling and penetration rates. Traffic state estimation from such probes is well surveyed \citep{seo2017survey}. Validation studies compare CV data with fixed sensors. \citet{kandiboina2023efficacy} reported penetration, speed bias and latency of a large CV feed against ground detectors and found that the CV feed recovered most sensor-defined speed-drop events (87.3\%). \citet{dimitrijevic2022coverage} measured Wejo coverage on New Jersey roadways by road class. \citet{luo2026penetration} found that spatially uneven probe penetration need not degrade probe-based macroscopic fundamental diagram estimation when a reliable mean penetration rate is applied. \citet{annimalla2026necessity} compared disaggregated CV data with Bluetooth and aggregated probe data on verified freeway congestion events and found that CV data detected onset earlier in most events. These studies treat CV-detected events as outputs to validate; none uses CV-derived events as the reference labels of a warning evaluation or measures how observation loss shapes those labels.

\paragraph{Congestion Onset, Incidents and Event Detection.}
Breakdown and bottleneck studies characterised when freeway flow breaks down \citep{filipovska2020breakdown,zechin2023breakdown,chiou2024breakdown,duan2023bottlenecks}. Deep learning models forecast network-scale traffic states with graph convolutional recurrent networks \citep{cui2020tgcrnn} and with multi-channel convolutional networks that add traffic volume to speed \citep{ke2020twostream}, and a dynamic Bayesian graph convolution network has learned from historical data how congestion propagates through a road network \citep{luan2022congestion}. \citet{aliari2019detection} detected major congestion events from wireless sensor data, and the STRIDE project on congestion onset built real-time identification tools from probe, Bluetooth and detector data \citep{list2022onset}. \citet{kummetha2022proactive} fused radar, loop, Bluetooth and CV data to predict the onset and intensity of congestion, with a mean prediction error of 30.2\%. Early-warning formulations exist for traffic \citep{jiang2022earlywarning}. Event detection from sparse trajectories has been scored for freeway crashes with CV waypoints \citep{kandiboina2025crash}, for incident-induced congestion at signalised intersections \citep{sun2025iic} and for incidents under sparse camera coverage \citep{zhu2025mstgl}. Our fixed operating point follows automatic incident detection, which since the California algorithms \citep{payne1978incident} has scored detectors by detection rate, false-alarm rate and time to detect. None of these studies fixes a false-alarm operating point for onset warnings and asks how the event labels themselves depend on observation.

\paragraph{Evaluation under Incomplete Observation.}
Missing-data theory distinguishes loss that is unrelated to the quantity of interest from loss that depends on it \citep{little2019missing}; the second kind can bias estimates when it is ignored, depending on the estimand. Several recent traffic studies are closely related. \citet{wu2026auditing} audited ultra-short-term speed forecasting from ride-hailing probes and showed that observed targets, valid predictions and input history do not coincide, so model rankings depend on the support used for evaluation; they reported congestion recall below 0.24 for full-coverage deep models. \citet{huang2026coverage} showed on METR-LA that forecasts over long sensor gaps rarely have observed targets, so unscorable forecasts hide coverage deficits. \citet{wu2026mask} kept observation masks and coverage as evidence in regional traffic-state severity assessment, and \citet{liu2026pma} estimated traffic states under visibility masks. Our study differs in target and controls. We score warnings of persistent onset \emph{events} with a measured lead, with thresholds frozen against a low false-alarm target, on loop and CV networks under one protocol. Controlled thinning then decomposes how CV observation loss constructs the event labels. We do not claim to be the first to treat coverage as part of evaluation.

\section{Data and Methods}
\label{sec:data}

\begin{figure}[t]
\centering
\includegraphics[width=\textwidth]{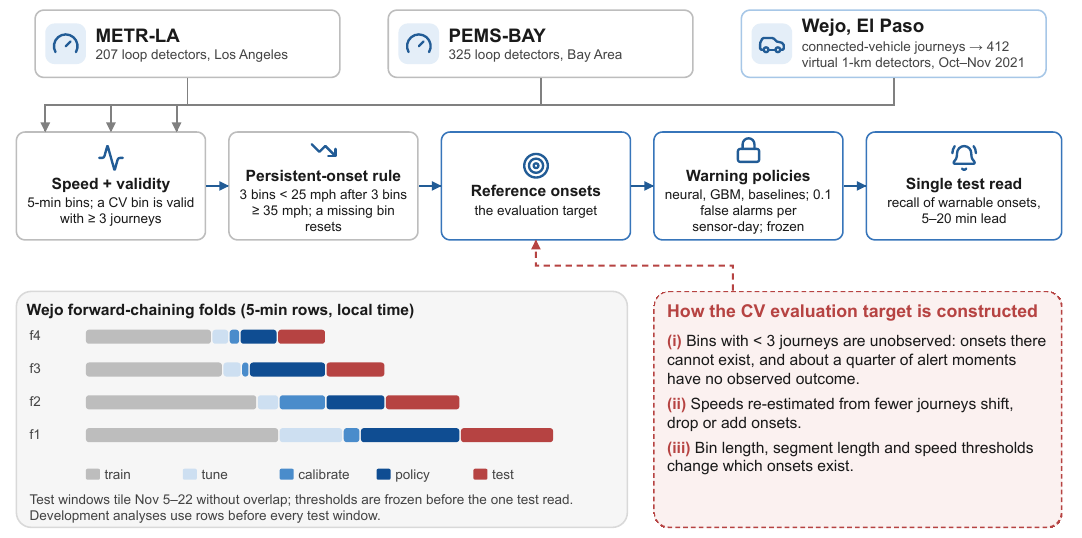}
\caption{Study design. Three data sources feed one label and evaluation pipeline. The reference onsets are computed upstream of every model; for Wejo, three mechanisms (red box) shape which onsets exist. The fold strip shows the four forward-chaining Wejo folds; their test windows tile 5--22 November 2021 without overlap, and fold 1 has the latest test window.}
\label{fig:design}
\end{figure}

\subsection{Data}
METR-LA (207 loop detectors, Los Angeles) and PEMS-BAY (325 loop detectors, San Francisco Bay Area) report 5-min speeds from the California Performance Measurement System (PeMS) in the processed release of \citet{li2018dcrnn}. Zero readings were treated as missing.

The Wejo data are anonymised CV journey points for El Paso, Texas, from late October to late November 2021. We mapped points to OpenStreetMap motorway carriageways of I-10, US-54 and Loop~375 and cut each carriageway into segments of about 1 km, giving 412 directional virtual detectors. A point joined the nearest densified vertex within 30 m whose bearing differed from its heading by at most \ang{45}. For each segment and 5-min bin we recorded the number of distinct journeys $k$, the mean of per-journey mean speeds, the share of points below 5 km/h and the share of hard decelerations. A bin is valid when at least $m=3$ journeys pass. Weekend bins were excluded from the warning evaluation by the preregistered protocol, so every Wejo warning rate below is per weekday-equivalent of exposure; the coverage summaries in the event accounting use all bins. Speeds were converted to mph so that one set of thresholds applies to all datasets. No outside detector record covers these corridors, so every statement about Wejo onsets concerns what the Wejo sample observes.

\subsection{Persistent Onset Definition}
\begin{figure}[t]
\centering
\includegraphics[width=\textwidth]{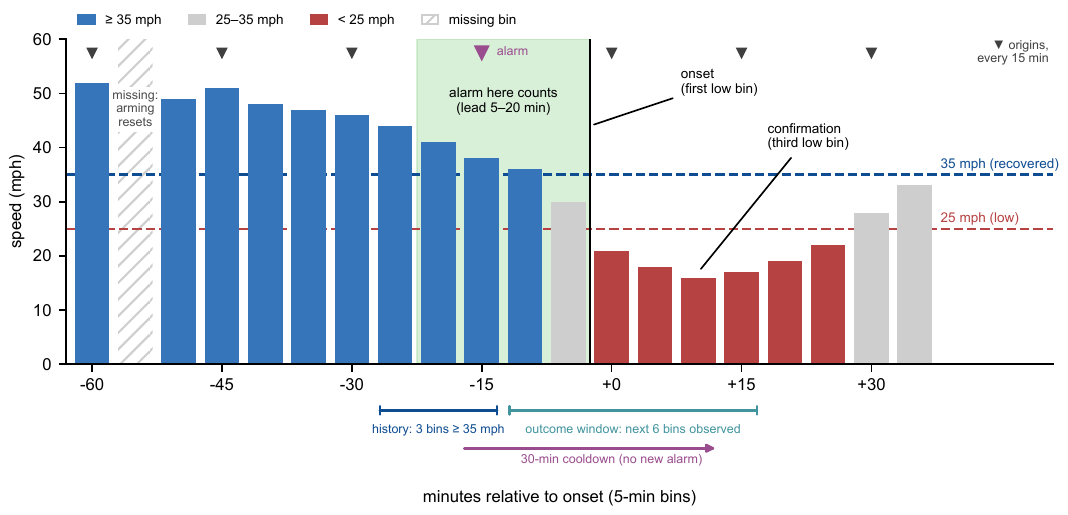}
\caption{The implemented warning rules on one detector. An alarm counts as a hit only inside the green window, giving leads of 5--20 min. The outcome window must be observed; a missing bin resets arming.}
\label{fig:timeline}
\end{figure}

A detector is armed after three valid bins at or above 35 mph. Its onset is the first bin of the next run of three valid bins below 25 mph, and its confirmation is the third bin of that run (Figure~\ref{fig:timeline}). A missing bin resets arming. An onset exists only where the detector was observed without a gap from the arming run to confirmation.

\subsection{Observability-Aware Scoring}
\label{sec:protocol}
Warning origins $t$ are scheduled every 15 min on each detector $s$, on a grid aligned to global bin indices; $t$ is the last completed 5-min bin when a warning is issued. Let $V_{s,b}$ indicate that bin $b$ is valid and $v_{s,b}$ be its speed. Two indicators describe what is observed around an origin:
\begin{align}
H_{s,t} &= \prod_{b=t-2}^{t} \ind\{V_{s,b}=1,\ v_{s,b}\ge 35\ \text{mph}\}, \\
O_{s,t} &= \prod_{b=t+1}^{t+6} V_{s,b}.
\end{align}
History eligibility $H$ thus includes the origin bin and is known at time $t$; outcome observability $O$ concerns the next six bins and is known only 30 min later. An origin is \emph{eligible} when $E_{s,t}=H_{s,t}\,O_{s,t}=1$, and \emph{unresolved} when $H_{s,t}=1$ and $O_{s,t}=0$. A history-only policy could issue an alarm at an unresolved origin, but at least one of the six future bins required for scoring is missing, so the origin is excluded from scoring even when part of the outcome is observed. The unresolved exposure of a network is
\begin{equation}
U = \frac{\sum_{s,t} H_{s,t}\,(1-O_{s,t})}{\sum_{s,t} H_{s,t}} .
\end{equation}
$U$ is a property of the observation process and is computed before any threshold or cooldown; it is the share of history-eligible origins without a complete outcome, not the share of issued alarms that would be unresolved.

Outside a cooldown, a policy issues an alarm at an eligible origin when its score is at least the frozen threshold. An alarm at origin $t$ is matched to the earliest-confirmed, not yet matched onset on the same detector with onset bin $\tau>t$ and confirmation bin $\tau+2\le t+6$, so leads range from 5 to 20 min. Each onset receives at most one hit; an unmatched alarm is a false alarm. An onset is \emph{warnable} when at least one eligible origin could produce a hit for it, and recall $R$ is the share of warnable onsets that receive a hit. Long-lead recall counts hits with a lead of at least 15 min over the same warnable-onset denominator. An origin is \emph{observable} when bins $t-2$ to $t+6$ are all valid, whatever the speed; false alarms are counted per observable sensor-day, the number of observable origins times 15 min divided by 1440 min. Observable sensor-days therefore include origins that fail the speed condition of $H$. A 30-min cooldown follows every issued alarm: an alarm at $t$ suppresses origins strictly before $t+6$. For a window of bins $[a,b)$ with zero-based global indices, scheduled origins satisfy $t\ge\max(a,11)$, $t<b-6$ and $t \bmod 3=0$; history bins may precede $a$. Each detector starts each evaluation window outside cooldown and with no matched onsets.

All warning results in this paper use a \emph{retrospective eligible-origin} evaluation, $A^{\text{retro}}$: a policy may alarm only at eligible origins, and only those alarms start a cooldown. Because eligibility uses $O$, the evaluation conditions on future observability, which a deployed system cannot know. As a post-hoc sensitivity we considered a history-only issuance counterfactual, $A^{\text{deploy}}$, on the same scheduled grid: the policy may alarm at every origin with $H=1$, scores and thresholds at eligible origins are unchanged, and alarms at unresolved origins are unscored but still start the same 30-min cooldown. An alarm at $t$ suppresses origins strictly before $t+6$, so the only later scheduled origin it can suppress is $t+3$. Eligibility at $t+3$ requires valid bins $t+1$ to $t+3$ for history and $t+4$ to $t+9$ for the outcome, which implies $O_{s,t}=1$ and contradicts $t$ being unresolved. An unresolved alarm therefore never suppresses an eligible origin, and by induction in time both rules issue identical alarms at eligible origins, whatever scores are assigned to unresolved origins. With the same matching and the same exposure denominator, recall and false-alarm rates are identical under $A^{\text{deploy}}$ and $A^{\text{retro}}$. We checked this on the labels of every test window (no unresolved origin was followed at $t+3$ by an eligible origin on the same detector) and on \DeploySeeds{} synthetic series with random scores, where the two rules agreed in every case. With a 45-min cooldown, they differed in \DeployCtrlDiff{} of the \DeploySeeds{} series. The equivalence says nothing about the number of additional alarms a history-only policy would issue at unresolved origins, so it does not measure total deployment workload.

\subsection{Warning Policies and Evaluation Protocol}
The neural policies use three backbones: a gated dilated causal convolutional network in the temporal convolutional family \citep[TCN;][]{bai2018tcn}, STID \citep{shao2022stid} and Graph WaveNet \citep[GWN;][]{wu2019gwn}. Each backbone was trained with a speed head that predicts a Gaussian mixture, and then frozen. The warning score is the probability of a three-bin run below 25 mph, computed from calibrated per-step and adjacent-pair probabilities through a first-order Markov completion. On Wejo we also trained GWN with the CV channels (GWN-CV) and gradient-boosted trees (GBM) with speed features only, with the CV channels added, and with journey starts in the upstream catchment added. Baselines are persistence, a time-of-week profile, a historical sensor-hour onset rate and a 16-feature logistic classifier.

Each policy alarms when its score is at least a threshold chosen on a policy slice to maximise recall subject to a calibration target of at most \Budget{} false alarms per observable sensor-day. Loop splits are chronological. Wejo uses four tiled forward-chaining folds (Figure~\ref{fig:design}), each with its own train, tune, calibrate, policy and test slices. Analysis plans were preregistered and hashed, and thresholds were frozen in hashed records before a single read of each test split. Five protocol deviations on Wejo were recorded before the test read (Appendix A). Loop neural results are given per seed (3 seeds). For Wejo neural policies, hit and false-alarm counts were averaged over 5 seeds before the ratios were formed.

Intervals are 95\% percentile intervals from a moving-block bootstrap over 24-h blocks of the calendar grid, including weekend blocks without evaluated origins (B = 1000) \citep{kunsch1989jackknife}; the preregistered protocol listed 48-h blocks, and the 24-h blocks were chosen in the post-read re-analysis described under Provenance of the Analyses. The Wejo test read spans \WDays{} calendar days, or \WWeekdays{} weekday-equivalents of evaluated exposure, so its intervals rest on few blocks; corridor $\times$ day blocks are reported as a check. Model contrasts are paired in both recall and false-alarm rate. No correction for multiple comparisons was applied; the contrasts are descriptive.

\subsection{Provenance of the Analyses}
\label{sec:provenance}
The analyses fall into four groups. (i) \emph{Frozen confirmatory}: the frozen thresholds and the per-split hit and false-alarm counts behind the frozen warning results, read once on test data under hashed preregistrations. (i$'$) \emph{Exploratory re-analysis of the read}: for Wejo, pooling across folds, averaging counts over seeds, the 24-h block intervals and the paired and corridor $\times$ day contrasts were specified in a hashed addendum after the test read; the pooled counts equal the sums of the frozen fold reports. (ii) \emph{Pre-registered development tests}: the per-onset observability diagnostic, three corrections of the evaluation target and a language-model backbone test (Appendix B), each hashed before its validation runs and judged by its own pass rule on development rows only. (iii) \emph{Exploratory}: the thinning, aggregation and ranking analyses and the six-rule retention--precision comparison of label rules, designed after the test reads (the comparison after the pooling correction failed); they use only Wejo rows before every test window (\WOnsetsDev{} reference onsets) or simulated journeys on loop development rows, except where a disclosed sensitivity says otherwise, and no test predictions were generated for them. (iv) \emph{Post-hoc re-tabulations made during manuscript revision}: per-weekday rates, the count of distinct validation cells, the share of mask-surviving onsets lost under native labels, the event-accounting table and the $A^{\text{retro}}$/$A^{\text{deploy}}$ equivalence check. These use stored outputs, labels and synthetic series; no new test predictions were generated and no threshold was retuned.

\section{Results}
\label{sec:results}

\subsection{Event Accounting of the Wejo Test Windows}
\label{sec:accounting}

Table~\ref{tab:accounting} follows the Wejo onsets in the four test windows to the opportunities that can be scored. Of the \WOnsetsTest{} constructed reference onsets, \WOppLeadFifteen{} (\WLongLeadShare) had an eligible origin at least 15 min before onset, \WShortOnly{} (\WShortOnlyShare) had one only at shorter lead, and \WNotWarnable{} (\WNotWarnShare) had none, so \WOppTotal{} (\WWarnShare) were warnable. An onset has no eligible origin when no origin in its lead window has three valid bins at or above 35 mph ending at the origin, as happens when speed declines gradually through 25--35 mph, or when a bin in the history or outcome window is missing. The stored accounting does not separate these causes. Across all history-eligible origins, \WUnresPooled{} were unresolved (\WUnres{} by fold). On METR-LA the share is \LaUnres{} and on PEMS-BAY \BayUnres. On Wejo, about one in four history-eligible origins lacks a complete outcome before any model is involved.

\begin{table}[t]
\centering
\caption{Event accounting of the Wejo test read, by fold in chronological order (local time, 2021). Warnable: onsets with at least one eligible origin 5--20 min before onset; lead $\ge$ 15 min: with an eligible origin at least 15 min before onset. History-eligible origins: origins with $H=1$; unresolved: share of these with $O=0$. Counts come from labels and observation only, not from any policy.}
\label{tab:accounting}
\footnotesize
\resizebox{\textwidth}{!}{%
\begin{tabular}{llccccc}
\toprule
Fold & Test window & Onsets & Warnable & Lead $\ge$ 15 min & History-eligible origins & Unresolved\\
\midrule
4 & Nov 05 14:35 -- Nov 08 13:40 & 20 & 9 & 7 & 15{,}132 & 23.9\%\\
3 & Nov 08 13:45 -- Nov 12 06:40 & 123 & 68 & 47 & 51{,}546 & 24.5\%\\
2 & Nov 12 06:45 -- Nov 16 21:55 & 93 & 45 & 32 & 43{,}012 & 22.7\%\\
1 & Nov 16 22:00 -- Nov 22 17:00 & 123 & 71 & 51 & 54{,}948 & 24.2\%\\
\midrule
All & Nov 05 14:35 -- Nov 22 17:00 & 359 & 193 & 137 & 164{,}638 & 23.9\%\\

\bottomrule
\end{tabular}}
\end{table}

On development rows, coverage in the hour before each onset was classified (Table~\ref{tab:conditions}). \CondSustainedPct{} of onsets (\CondSustained{} of \ThinRef) came from stretches in which all 12 previous bins were valid with a median of at least five journeys. These stretches made up \ExpSustainedAll{} of all sensor-bins and \ExpSustainedWk{} of weekday 06--20~h bins. No onset arose from sparse stretches, which made up \ExpSparseWk{} of weekday 06--20~h bins (\ExpSparseAll{} of all sensor-bins, most of them at night or on weekends). The definition partly forces this result, because an onset needs unbroken valid bins.

\begin{table}[t]
\centering
\caption{Coverage in the 12 bins before each reference onset and the share of sensor-bins in each condition (Wejo development rows). Sustained: all 12 bins valid and a median of at least five journeys; low-count: all valid, median below five; intermittent: 50--99\% of bins valid; sparse: fewer than 50\% valid. Sensor-bin shares apply the same rule to the 12 bins before each sensor-bin.}
\label{tab:conditions}
\footnotesize
\begin{tabular}{lccc}
\toprule
Condition & Reference onsets & All sensor-bins & Weekday 06--20 h bins\\
\midrule
sustained & 258 & 22.6\% & 43.6\%\\
intermittent & 6 & 20.0\% & 31.8\%\\
low-count & 1 & 0.4\% & 0.7\%\\
sparse & 0 & 57.0\% & 23.9\%\\

\bottomrule
\end{tabular}
\end{table}

\subsection{Frozen Warning Policies}
\label{sec:warnings}

\begin{table}[t]
\centering
\caption{Selected frozen policies on the single test read (full results in Table~\ref{tab:operational}). Recall of warnable onsets; realised false alarms (FA) per observable sensor-day against a calibration target of \Budget. Loop neural rows: range over 3 seeds, with no interval around the range; per-seed intervals are shown in Figure~\ref{fig:tradeoff}. Wejo neural rows: hit and false-alarm counts averaged over 5 seeds before the ratio; the last column gives the per-seed range. $^\dagger$Realised FA above the target in at least one seed.}
\label{tab:operational-compact}
\footnotesize
\resizebox{\textwidth}{!}{%
\begin{tabular}{lccccc}
\toprule
Policy & Recall & 95\% CI & FA/sensor-day & 95\% CI & Recall, lead $\ge$ 15 min\\
\midrule
\multicolumn{6}{l}{\textit{METR-LA} (1248 onsets with a warning opportunity)}\\
\quad GWN (3 seeds) & 0.291--0.323 &  & 0.108--0.121$^\dagger$ &  & 0.139--0.164\\
\quad STID (3 seeds) & 0.226--0.244 &  & 0.096--0.111$^\dagger$ &  & 0.127--0.137\\
\quad Profile & 0.172 & [0.140, 0.209] & 0.129$^\dagger$ & [0.095, 0.167] & 0.119\\
\quad Logistic & 0.054 & [0.044, 0.062] & 0.097 & [0.076, 0.119] & 0.019\\
\addlinespace
\multicolumn{6}{l}{\textit{PEMS-BAY} (1299 onsets with a warning opportunity)}\\
\quad GWN (3 seeds) & 0.368--0.391 &  & 0.088--0.097 &  & 0.244--0.250\\
\quad STID (3 seeds) & 0.384--0.392 &  & 0.094--0.099 &  & 0.246--0.252\\
\quad Profile & 0.199 & [0.170, 0.228] & 0.159$^\dagger$ & [0.112, 0.215] & 0.152\\
\quad Logistic & 0.192 & [0.170, 0.212] & 0.080 & [0.063, 0.100] & 0.097\\
\addlinespace
\multicolumn{6}{l}{\textit{Wejo} (193 onsets with a warning opportunity)}\\
\quad GWN (5 seeds) & 0.122 & [0.092, 0.168] & 0.086 & [0.075, 0.100] & 0.041--0.062\\
\quad STID (5 seeds) & 0.090 & [0.060, 0.126] & 0.058 & [0.043, 0.076] & 0.052--0.083\\
\quad GBM (+CV, demand) & 0.083 & [0.056, 0.119] & 0.090 & [0.076, 0.109] & 0.031\\
\quad Profile & 0.073 & [0.024, 0.122] & 0.057 & [0.029, 0.088] & 0.057\\
\quad Logistic & 0.005 & [0.000, 0.015] & 0.011 & [0.001, 0.027] & 0.005\\

\bottomrule
\end{tabular}}
\end{table}

\begin{figure}[t]
\centering
\includegraphics[width=\textwidth]{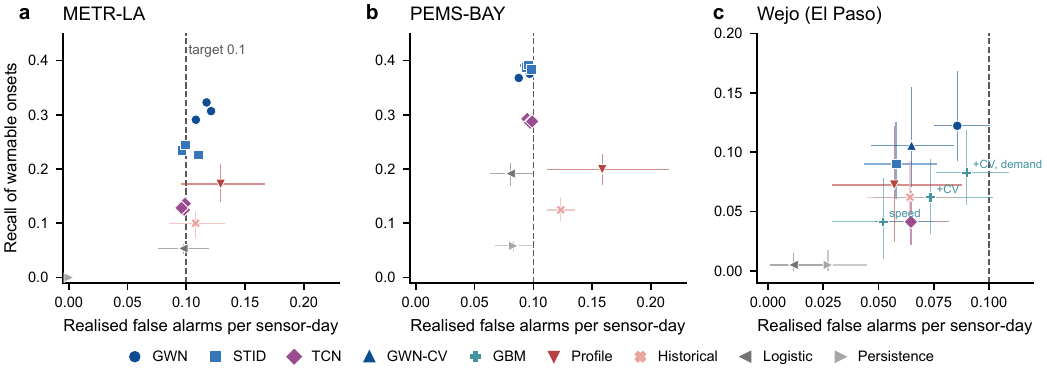}
\caption{Recall against realised false alarms per sensor-day for every frozen policy on the test read. Bars: 95\% day-block bootstrap intervals (loop neural models are shown per seed). Dashed line: the false-alarm calibration target.}
\label{fig:tradeoff}
\end{figure}

Table~\ref{tab:operational-compact} and Figure~\ref{fig:tradeoff} give the test results under the frozen thresholds in the retrospective evaluation $A^{\text{retro}}$. On METR-LA, GWN warned \LaGwnRec{} of the \LaOpp{} warnable onsets at a realised false-alarm rate of \LaGwnFa, above the calibration target; STID warned \LaStidRec{} and also exceeded the target in at least one seed. The time-of-week profile and the historical rate exceeded the target on both loop networks. On PEMS-BAY, every neural policy stayed at or below the target, and the seed ranges of GWN (\BayGwnRec) and STID (\BayStidRec) overlapped.

On Wejo, GWN warned \WGwnRec{} \WGwnRecCI{} of the \WOppTotal{} warnable onsets at \WGwnFa{} false alarms per sensor-day, STID \WStidRec, and the profile \WProfileRec. Every pooled realised rate was at or below the target. Long-lead recall (hits with lead of at least 15 min over the same \WOppTotal{} warnable onsets, of which \WOppLeadFifteen{} had an eligible origin at that lead) was at most \WLeadFifteenMax{} for any policy and seed.

Paired Wejo contrasts (Table~\ref{tab:contrasts}) placed the policies at different operating points; none was compared at a matched false-alarm rate. GWN warned more onsets than the profile (\WGwnProfDR{} \WGwnProfDRCI), with a false-alarm difference of \WGwnProfDF{} per sensor-day whose interval reaches zero (\WGwnProfDFCI). GWN gained recall over STID with more false alarms. The recall intervals of the GBM with CV channels against the speed-only GBM, and of GWN with CV channels against GWN, reach zero; the first raised and the second lowered false alarms. STID gained recall over TCN at a similar false-alarm rate. The demand-channel recall interval reaches zero under day blocks, and it and the GWN--STID interval include zero under corridor $\times$ day blocks.

\begin{table}[t]
\centering
\caption{Paired Wejo contrasts (A $-$ B) in recall and in false alarms per sensor-day. Recall intervals are given for the primary day blocks and for corridor $\times$ day blocks. Differences were computed before rounding, so they can differ in the last digit from differences of the rounded values in Table~\ref{tab:operational-compact}.}
\label{tab:contrasts}
\footnotesize
\resizebox{\textwidth}{!}{%
\begin{tabular}{lccccc}
\toprule
A $-$ B & $\Delta$ recall & 95\% CI (day) & 95\% CI (corridor $\times$ day) & $\Delta$ FA & 95\% CI (day)\\
\midrule
GWN $-$ Profile & +0.050 & [0.008, 0.107] & [0.001, 0.098] & +0.029 & [0.000, 0.060]\\
GWN $-$ STID & +0.032 & [0.001, 0.072] & [$-$0.008, 0.078] & +0.028 & [0.012, 0.044]\\
STID $-$ TCN & +0.049 & [0.012, 0.089] & [0.015, 0.088] & $-$0.007 & [$-$0.022, 0.014]\\
GBM +CV $-$ GBM speed & +0.021 & [0.000, 0.043] & [0.004, 0.040] & +0.021 & [0.005, 0.035]\\
GWN-CV $-$ GWN & $-$0.017 & [$-$0.038, 0.000] & [$-$0.037, 0.001] & $-$0.021 & [$-$0.036, $-$0.009]\\
GBM +demand $-$ GBM +CV & +0.021 & [0.000, 0.047] & [$-$0.004, 0.047] & +0.016 & [$-$0.008, 0.044]\\

\bottomrule
\end{tabular}}
\end{table}

Under the frozen thresholds, the retrospective evaluation recorded \WorkAlertsAll{} scorable alarms per weekday-equivalent across all 11 Wejo policies on the 412-detector network, and \WorkAlertsMain{} across the neural, GBM, profile and historical-rate policies (Table~\ref{tab:workload}). These counts exclude any alarms a history-only policy would issue at unresolved origins, so they do not measure total deployment workload. False alerts outnumbered correct ones at least \WorkRatioMin{} to 1 for every policy, because the false-alarm budget applies to every observable sensor-day while only about \WOppPerDay{} warnable onsets occurred per weekday-equivalent. The share of neural-policy alerts within 2 km and 15 min of another alert on the same carriageway was \WorkLinked; merging them cut notifications by \WorkMergeCut.

\subsection{Effect of Journey Thinning on Onset Labels}
\label{sec:thinning}

\begin{figure}[t]
\centering
\includegraphics[width=\textwidth]{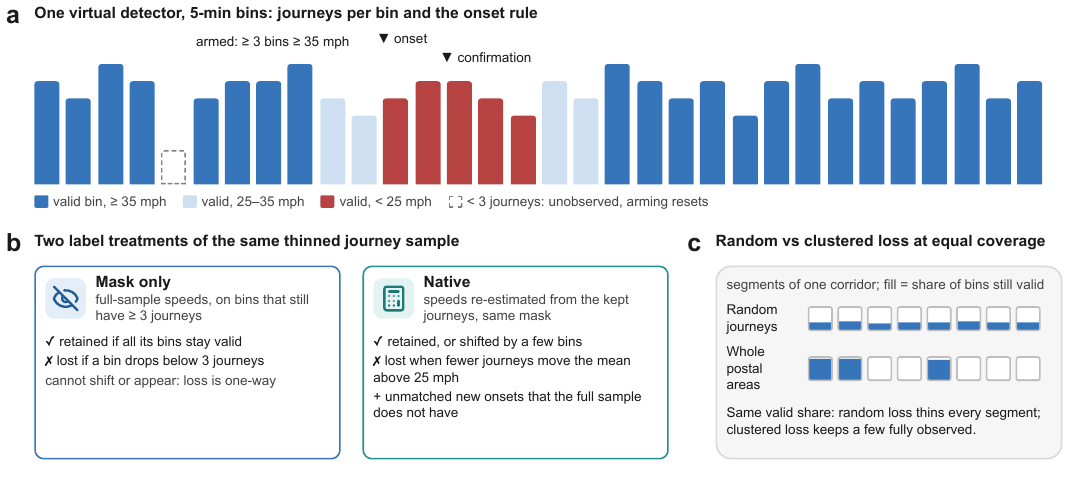}
\caption{How an onset label is made and lost (illustrative, not data). (a) Journeys per bin (bar height) and the onset rule on one detector. (b) The two label treatments of one thinned journey sample. (c) Random and clustered loss at the same valid share: random loss thins every segment, clustered loss leaves a few segments fully observed.}
\label{fig:label}
\end{figure}

\begin{figure}[t]
\centering
\includegraphics[width=\textwidth]{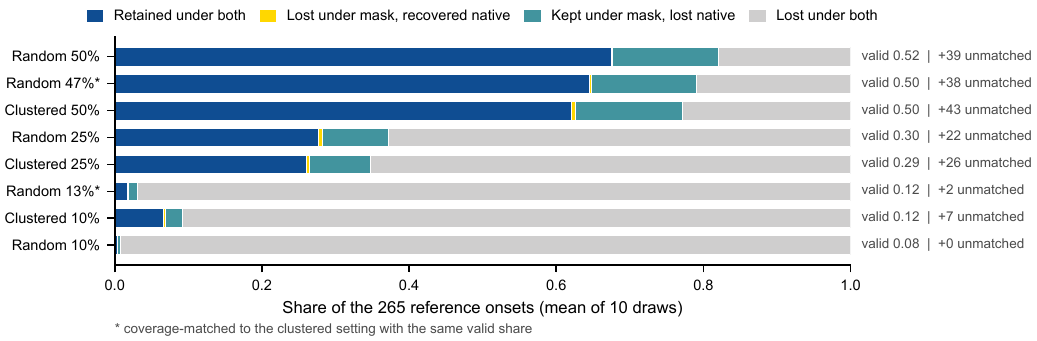}
\caption{Paired event-level accounting of thinning on development rows. Each bar classifies the \ThinRef{} reference onsets for one setting (mean of 10 draws). Right: mean valid share of weekday daytime bins and mean number of unmatched native onsets.}
\label{fig:paired}
\end{figure}

We thinned the Wejo journeys and recomputed labels on rows before every test window. Random thinning kept each journey with a fixed probability; clustered thinning dropped all journeys starting in randomly chosen postal-code areas, which mimics uneven fleet loss. Each setting had 10 draws. Two random levels (13\% and 47\%) were matched to the valid share of the clustered settings. Each thinned sample received two label treatments (Figure~\ref{fig:label}b). \emph{Mask-only} labels keep the full-sample speeds but only on bins that still have at least three journeys; they isolate the loss of valid observations. \emph{Native} labels use speeds re-estimated from the kept journeys on the same mask. A reference onset counts as matched when the variant has an onset on the same detector within $\pm 15$ min. For every draw, each of the \ThinRef{} reference onsets falls into exactly one class (Table~\ref{tab:paired}, Figure~\ref{fig:paired}).

Onsets lost under the mask were almost never recovered by native labels (\RecoveredRange{} onsets per draw at any setting). At random 50\% retention, \RfiftyKeepBoth{} of reference onsets were retained under both treatments and \RfiftyLostBoth{} were lost under both; at 25\%, \RtwentyfiveLostBoth{} were lost under both. Native labels lost a further \NativeExtraSurv{} of the onsets that survived the mask (the mean number lost under native labels divided by the mean number retained under the mask) (\NativeExtraRange{} of all reference onsets) across random and clustered loss at 50\% and 25\% retention. They also added onsets that matched no reference onset: \RfiftyUnmatched{} per draw at 50\% and \RtwentyfiveUnmatched{} at 25\%. We call these onsets unmatched, not spurious, because the data cannot say which estimate is physically right.

\begin{figure}[t]
\centering
\includegraphics[width=\textwidth]{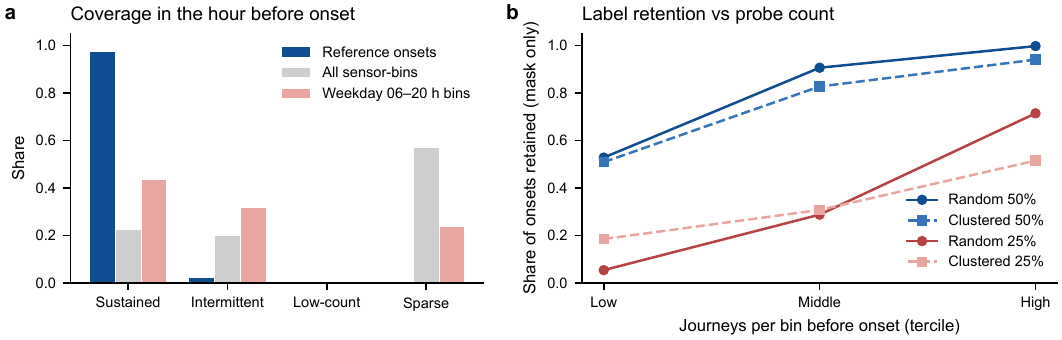}
\caption{(a) Share of reference onsets and of sensor-bins by coverage in the previous hour. (b) Share of onsets retained under the mask by tercile of journeys per bin before onset.}
\label{fig:conditions}
\end{figure}

Across the \ThinRef{} onsets, the median journeys per valid bin in the hour before onset was \JbMed. Its Spearman correlation with an onset's retention under the mask was \RhoJourneysMask{} across the four thinning settings, far stronger than that of duration or minimum speed (Table~\ref{tab:explain}). At random 25\% retention, \TerLowRtwentyfive{} of onsets in the lowest journey tercile survived under the mask against \TerHighRtwentyfive{} in the highest (Figure~\ref{fig:conditions}). The association is largely mechanical: fewer journeys per bin make a bin more likely to fall below three journeys.

At equal valid share, clustered and random loss left different onsets (Table~\ref{tab:paired}). At a valid share of \CluTenValid, clustered loss retained \CluTenKeep{} $\pm$ \CluTenSd{} reference onsets under both treatments, against \RanThirteenKeep{} $\pm$ \RanThirteenSd{} under coverage-matched random loss. At a valid share near 0.5 the two retained similar numbers (\CluFiftyBoth{} and \RanFortysevenBoth), but clustered loss varied more across draws.

The effect of thinning on warning skill itself could not be resolved. We trained the GBM on thinned inputs and scored it against fixed full-sample reference onsets on the fold-4 development timeline, which precedes every test window. Only \FixRefFour{} reference onsets had a warning opportunity, and full-data recall was at most about \FixRefRec. A disclosed sensitivity on the fold-1 development slice (\FixRefOne{} opportunities; it overlaps the chronologically earlier fold 2--4 test windows and was run after the reads) gave similar recall. With native labels, the number of warnable onsets fell from \FixRefOne{} to \NativeOppFifty{} at 50\% retention and to \NativeOppTwentyfive{} at 25\%.

\subsection{Effect of Aggregation and Threshold Choices on Onset Labels}
\label{sec:design}

\begin{figure}[t]
\centering
\includegraphics[width=\textwidth]{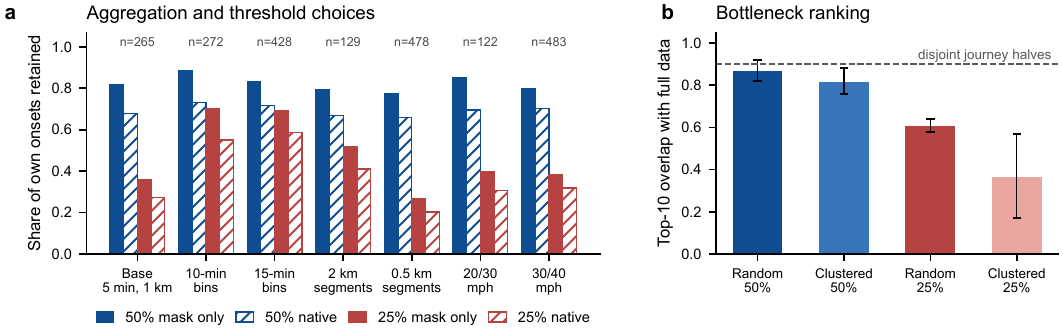}
\caption{(a) Share of each variant's own onsets retained at 50\% and 25\% journey retention, under the mask and with native labels; $n$ = onsets in the variant. (b) Top-10 bottleneck overlap with the full data (native labels; mean $\pm$ SD over 10 draws); dashed line: disjoint journey halves.}
\label{fig:design-choices}
\end{figure}

Lowering the minimum-journey rule $m$ kept more reference onsets and created more unmatched ones (Table~\ref{tab:mthreshold}). We also rebuilt the labels with 10- and 15-min bins, 2-km and 0.5-km segments (the latter re-matched from raw points), and speed thresholds of 20/30 and 30/40 mph (Table~\ref{tab:aggregation}, Figure~\ref{fig:design-choices}a). Each variant gave \AggOnsets{} onsets instead of \ThinRef, and \AggMatched{} of variant onsets matched a base onset, where a match requires the same carriageway, an overlapping extent and $\pm$15 min. The onset run was 3 bins (15 min) with 5-min bins, 2 bins (20 min) with 10-min bins and 1 bin (15 min) with 15-min bins, so neither the bin count nor the duration was held exactly fixed. Among the temporal-bin variants, 15-min bins gave the most onsets (428) and the highest valid share (0.90). Aggregation also changes speed smoothing and the support of the onset definition. Because each variant is scored against its own onsets, differences in retention mix observation effects with changes in which events qualify. These differences are specific to each configuration and do not show better recovery of a fixed set of onsets. In every variant, native labels retained fewer onsets than mask-only labels at both retention levels. Under the mask, 25\% retention kept \AggBaseRtf{} of onsets in the base setting, \AggBinTenRtf{} with 10-min bins, \AggTwoKmRtf{} with 2-km segments and \AggHalfKmRtf{} with 0.5-km segments.

\begin{table}[t]
\centering
\caption{Aggregation and threshold sensitivity on development rows. Matched shares use the same carriageway, overlapping extent and $\pm$15 min. Retention is against each variant's own onsets (5 draws). The paired thinning (10 draws, Table~\ref{tab:paired}), this sensitivity and the label-rule comparison (20 draws, Table~\ref{tab:frontier}) are separate analyses, so their base-rule retention values at the same nominal retention are analysis-specific.}
\label{tab:aggregation}
\footnotesize
\resizebox{\textwidth}{!}{%
\begin{tabular}{lcccccc}
\toprule
Variant & Onsets & Valid share & Base matched & Variant matched & 50\%: mask / native & 25\%: mask / native\\
\midrule
base (5 min, 1 km, 25/35 mph) & 265 & 0.73 & 1.00 & 1.00 & 0.82 / 0.68 & 0.36 / 0.27\\
10-min bins & 272 & 0.86 & 0.77 & 0.75 & 0.89 / 0.73 & 0.70 / 0.55\\
15-min bins & 428 & 0.90 & 0.85 & 0.52 & 0.83 / 0.72 & 0.69 / 0.59\\
2 km segments & 129 & 0.76 & 0.55 & 0.86 & 0.80 / 0.67 & 0.52 / 0.41\\
0.5 km segments & 478 & 0.70 & 0.85 & 0.73 & 0.78 / 0.66 & 0.27 / 0.20\\
20/30 mph & 122 & 0.73 & 0.41 & 0.89 & 0.85 / 0.70 & 0.40 / 0.31\\
30/40 mph & 483 & 0.73 & 0.75 & 0.41 & 0.80 / 0.70 & 0.38 / 0.32\\

\bottomrule
\end{tabular}}
\end{table}

A bottleneck ranking, the segments ordered by onset count, was relatively stable under moderate random thinning (Figure~\ref{fig:design-choices}b, Table~\ref{tab:ranking}). Disjoint halves of the journeys agreed on \RankHalves{} of the top 10 segments. Random 50\% retention kept \RankRfifty{} of the top 10 while it lost \RfiftyLostMask{} of reference onsets under the mask alone. At 25\% the overlap fell to \RankRtwentyfive{} under random loss and \RankCtwentyfive{} (SD \RankCtwentyfiveSd) under clustered loss.

\subsection{Observability Prediction, Scoring Bias and Label Rules}
\label{sec:observability}

The remaining tests need reference onsets that do not depend on the journeys, which the Wejo corridors lack. Besides Wejo thinning, they used the two loop networks with simulated journeys on development rows. Journeys per bin were Poisson with the Wejo weekday profile. Each journey speed was the loop speed plus an error resampled from Wejo per-journey residuals. Onsets on the loop speed served as the loop-reference onsets. The per-onset observability diagnostic and the three corrections were preregistered and hashed before their validation runs (Appendix A); the six-rule comparison was designed after the pooling correction failed and is exploratory.

\paragraph{Per-Onset Observability.}
For onset $j$ on detector $s$, let $B_j$ be the bins from the start of its arming run to its confirmation. The predicted probability that the onset stays observable is
\begin{equation}
\hat\pi_j = \prod_{b\in B_j} P\!\left(N_{s,b}\ge m\right), \qquad N_{s,b}\sim \text{Poisson}\!\left(\hat\lambda_{s,b}\right),
\end{equation}
where $\hat\lambda_{s,b}$ is the leave-one-day-out weekday mean of the study's own observed journey counts for detector $s$ in the half-hour slot of bin $b$. The model assumes Poisson counts that are independent across bins given their mean, and a mean that is stable across weekdays. It needs no full-fleet counts: under thinning, $\hat\lambda$ is computed from the thinned counts themselves, so stable loss is absorbed into $\hat\lambda$. The pre-registered pass rule for a validation cell was a mean absolute error (MAE) between $\hat\pi_j$ and the empirical survival rate of at most 0.10 and a calibration slope in [0.8, 1.2], where the slope is that of an ordinary least-squares regression, with intercept, of each onset's empirical survival rate on $\hat\pi_j$.

The validation crossed three networks with four loss patterns (random; spatially clustered; time-of-day dependent; state-dependent, in which bins slower than 35 mph keep journeys with probability reduced by 40\%) and two retention levels; this 24-cell design was supplemented by four alternative-noise cells and two full-count cells. The check passed in \MoneCells{} cells. Of these 30 cells, \MoneDupCells{} repeated loop cells with a second speed-noise model and \MoneFullCells{} used full counts without thinning; over the remaining distinct thinned cells it passed in \MoneDistinct. On Wejo, where journeys are real, predicted and observed survival under random, clustered and time-of-day loss differed by an MAE of \MoneWejoMae. In the loop cells without state-dependent loss the MAE was \MoneLoopMae{} (calibration slope \MoneLoopSlope); because the simulated counts are Poisson, this mainly checks the implementation. All \MoneFailCells{} failures were state-dependent cells (calibration slope \MoneSthreeSlope{} on the loops; on Wejo, MAE up to \MoneSthreeWejoMae). There, loss depends on the traffic state the label measures, so past counts under-predict loss at slow bins. The diagnostic predicts count-based survival under masking, given a known reference onset and its required bins. It does not predict whether re-estimated speeds keep the same native label, whether an unobserved physical event occurred, or whether a future alert will be reliable, and because $\hat\lambda$ uses other weekdays, including later ones, it is not a real-time flag.

\paragraph{Recall against Thinned Labels.}
We scored synthetic alert series that warn each reference onset with probability 0.5, independent of coverage, plus false alerts at the operating rate. Against full-data labels their expected recall is 0.5 by construction. Against labels recomputed from thinned journeys, the same alerts scored \NullNaiveBias{} lower in every setting at 50\% and 25\% retention, because thinning adds onsets that no alert anticipates. An oracle that scored only surviving reference onsets, each weighted by the inverse of its survival rate across draws (a H\'ajek estimator), had a bias of \NullOracleBias. A simple speed-drop rule, which alerts when three valid bins show a fall of at least 10 mph to below 40 mph, behaved differently: on Wejo its recall against thinned labels was \AoneWejoBias{} higher than against full-data labels. The bias depends on how an alert rule's hit rate differs between onsets that survive thinning and onsets that thinning removes or adds.

\paragraph{Pre-Registered Corrections.}
Three pre-registered attempts to correct recall or to build labels that need fewer journeys failed their checks (Table~\ref{tab:correction}). Inverse-probability weighting with a label-change model failed its calibration check in all \MethodEvalCells{} cells: the flip component missed its band in \MtwoFlipFail{} cells, and the added-onset ratio fell inside 0.8--1.25 in only \MtwoAddInBand{} (range \MtwoAddRatio). On synthetic alerts at 50\% retention, the weighted recall did not halve the naive bias in any network or loss pattern. Count-aware hidden Markov labels were stopped at their first check because the two-state model labelled \CaolMap{} onsets where the rule finds \CaolTruth{} on noise-free speeds, although its count-aware noise term held on real Wejo journeys. Count pooling raised retention from \CplSmokeHthreeR{} to \CplSmokeR{} but reached a label precision of \CplSmokeP, below the required 0.80.

\begin{table}[t]
\centering
\caption{Three pre-registered corrections of the CV evaluation target (development rows; loop networks with simulated journeys and loop-reference labels). $^*$Stopped at the pre-registered smoke check (METR-LA, 25\% of journeys, 20 evaluation detectors, 3 seeds).}
\label{tab:correction}
\footnotesize
\begin{tabular}{p{0.2\textwidth}p{0.36\textwidth}p{0.34\textwidth}}
\toprule
Correction & Pre-registered pass rule (main) & Outcome\\
\midrule
Survival weighting + label-change model & Flip rate within 0.05 and slope 0.7--1.3; added-onset ratio 0.8--1.25; corrected recall bias at most half the naive bias & Failed in all \MethodEvalCells{} cells; flip check failed in \MtwoFlipFail; added-onset ratio \MtwoAddRatio\\
Count-aware HMM labels$^*$ & Agreement with the rule on noise-free speed $\ge 0.9$; half the unmatched onsets of the base rule & Agreement \CaolAgree{} (\CaolMap{} vs \CaolTruth{} onsets)\\
Count pooling$^*$ & Retention gain $\ge 0.10$; precision $\ge 0.80$; better than accepting 1--2 journeys & Precision \CplSmokeP{} at retention \CplSmokeR\\
\bottomrule
\end{tabular}
\end{table}

\begin{figure}[t]
\centering
\includegraphics[width=\textwidth]{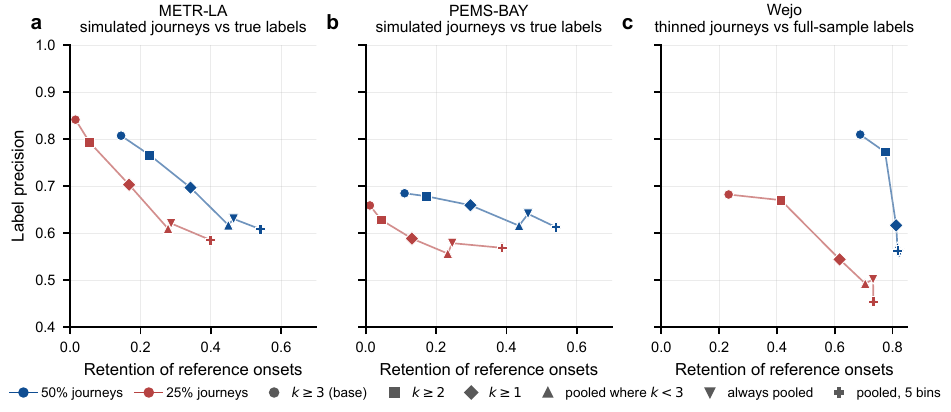}
\caption{Retention and precision of six label rules at 50\% and 25\% of journeys. (a, b) Loop networks with simulated journeys, scored against onsets on the loop speed. (c) Wejo thinned journeys, scored against full-sample onsets. Lines connect rules in order of retention.}
\label{fig:frontier}
\end{figure}

\paragraph{Retention and Precision of Label Rules.}
After the pooling test failed, we computed retention and precision of six label rules with all evaluation detectors and 20 seeds; this analysis is exploratory and descriptive (Table~\ref{tab:frontier}, Figure~\ref{fig:frontier}). Precision is the share of a rule's onsets that match a reference onset within $\pm$15 min. With all simulated journeys, at Wejo-like counts, the base rule kept \FullHthreeR{} of loop-reference onsets with precision \FullHthreeP. At 25\% retention on METR-LA, the base rule kept \FrMetrTwentyfiveHthreeR{} of loop-reference onsets with precision \FrMetrTwentyfiveHthreeP; accepting single-journey bins kept \FrMetrTwentyfiveHoneR{} at \FrMetrTwentyfiveHoneP, and pooling kept \FrMetrTwentyfiveCplR{} at \FrMetrTwentyfiveCplP. On both loop networks, at both thinning levels and at full simulated counts, every looser rule kept more loop-reference onsets than the base rule at lower or equal precision. On Wejo the same pattern held against the full-sample labels. Onsets planted in the Wejo journeys as sharp drops to 15 mph showed the recall side: pooling found \PlantCplR{} of them against \PlantHthreeR{} for the base rule. No tested rule improved both retention and precision over the base rule.

\begin{table}[t]
\centering
\caption{Retention / precision of six label rules (descriptive). Loops: simulated journeys against loop-reference onsets, 20 seeds, evaluation detectors; 100\% means Wejo-like full counts. $^\dagger$Wejo: thinned journeys against full-sample onsets, 20 draws.}
\label{tab:frontier}
\footnotesize
\resizebox{\textwidth}{!}{%
\begin{tabular}{llcccccc}
\toprule
Network & Journeys & $k\ge 3$ (base) & $k\ge 2$ & $k\ge 1$ & Pooled where $k<3$ & Always pooled & Pooled, 5 bins\\
\midrule
METR-LA & 100\% & 0.34 / 0.78 & 0.41 / 0.75 & 0.51 / 0.70 & 0.59 / 0.65 & 0.60 / 0.66 & 0.64 / 0.66\\
METR-LA & 50\% & 0.14 / 0.81 & 0.23 / 0.77 & 0.34 / 0.70 & 0.45 / 0.62 & 0.46 / 0.63 & 0.54 / 0.61\\
METR-LA & 25\% & 0.02 / 0.84 & 0.06 / 0.79 & 0.17 / 0.70 & 0.28 / 0.61 & 0.29 / 0.62 & 0.40 / 0.59\\
PEMS-BAY & 100\% & 0.28 / 0.76 & 0.37 / 0.74 & 0.48 / 0.69 & 0.58 / 0.66 & 0.62 / 0.69 & 0.65 / 0.67\\
PEMS-BAY & 50\% & 0.11 / 0.68 & 0.17 / 0.68 & 0.30 / 0.66 & 0.44 / 0.62 & 0.46 / 0.64 & 0.54 / 0.61\\
PEMS-BAY & 25\% & 0.01 / 0.66 & 0.04 / 0.63 & 0.13 / 0.59 & 0.23 / 0.56 & 0.25 / 0.58 & 0.39 / 0.57\\
Wejo$^\dagger$ & 50\% & 0.69 / 0.81 & 0.77 / 0.77 & 0.81 / 0.62 & 0.82 / 0.57 & 0.82 / 0.56 & 0.82 / 0.56\\
Wejo$^\dagger$ & 25\% & 0.23 / 0.68 & 0.41 / 0.67 & 0.62 / 0.54 & 0.71 / 0.49 & 0.73 / 0.50 & 0.73 / 0.45\\

\bottomrule
\end{tabular}}
\end{table}

\section{Discussion}
\label{sec:discussion}

\paragraph{Interpretation of the Results.}
Observation loss acted on the Wejo evaluation at three points. Almost all development onsets came from fully observed, well-travelled stretches, so loss shaped which onsets could be constructed. Journey counts and congestion both rise with traffic volume, so this association alone does not isolate observation; the thinning experiments, which remove journeys at fixed traffic, do. Of \WOnsetsTest{} constructed test onsets, \WNotWarnable{} had no eligible warning origin; this exclusion combines the high-speed history requirement, the scheduled origin times and the observation requirements, and the stored accounting does not separate the share due to missing observations. About a quarter of history-eligible origins lacked a complete outcome, so loss also limited which origins could be scored. A Wejo recall of \WGwnRec{} is therefore a statement about the \WOppTotal{} onsets that passed these filters. It is not an estimate of how many congestion onsets on the three corridors a deployed system would warn.

\paragraph{Uncertainty in the Full-Sample Reference.}
The loop simulations bear on the Wejo reference. At Wejo-like full counts, the base rule kept only \FullHthreeR{} of loop-reference onsets, at precision \FullHthreeP. The two-network range is descriptive, not an uncertainty interval, and it is not an empirical estimate of the share of physical El Paso onsets that Wejo observes. It is a conditional sensitivity result: it holds for loop speed dynamics observed through simulated journeys with Wejo-like counts and per-journey errors, not for the El Paso corridors. If the Wejo sample behaves similarly, the full-sample reference used throughout this paper may omit many physical onsets and include labels that a denser measurement system would not confirm. We do not rescale the Wejo recall by this factor, because the selection depends on the onset and the alert rule.

\paragraph{Limits of Statistical Correction.}
The thinned-label bias depends on how an alert rule's hit rate differs between onsets that survive and onsets that thinning removes or adds, so neither its size nor its sign can be read from the thinned data alone. Survival weighting can address removed onsets when observability is predictable, but the label-change model did not predict which onsets flip or appear. Loss that depends on unobserved traffic state can constitute a missing-not-at-random mechanism \citep{little2019missing}; it violated the stable-rate assumption of the count model, and all six state-dependent cells failed. Real fleet loss on congested segments, for example drivers rerouting away from queues, could take this form.

\paragraph{Label Design as Part of the Evaluation Target.}
Bin length, segment length, speed thresholds and the minimum-journey rule changed the event set: only \AggMatched{} of variant onsets matched a base onset. Longer bins and segments pooled more journeys and kept more of their own onsets at low retention, at the cost of temporal or spatial detail. Coarse products such as a bottleneck ranking were more stable than single onsets. A recall computed on one label configuration need not hold for another.

\paragraph{Reporting Checklist.}
A CV warning study can make its recall interpretable by reporting:
\begin{enumerate}
\item the event accounting from reference onsets to warnable onsets and to onsets with the target lead, as in Table~\ref{tab:accounting};
\item the unresolved exposure $U$, and whether the scored alarms depend on conditioning eligibility on future observation ($A^{\text{retro}}$ versus $A^{\text{deploy}}$), which depends on the cooldown and origin spacing;
\item the coverage conditions in which the reference onsets occur;
\item the minimum-journey rule, bin length, segment length and speed thresholds, and where the label rule sits on the retention--precision trade-off;
\item the predicted count-based survival of each reference onset under masking, from the study's own journey counts, with a check for state-dependent loss.
\end{enumerate}
Journey counts per bin are available in real time, and their weekday means predicted the count-based survival of known reference onsets under the non-state-dependent mechanisms tested. A reliability flag on alerts would need a predictor built from past days only; such a flag was not tested.

\paragraph{Loop and Connected-Vehicle Comparison.}
The loop and Wejo results come from different cities, periods and sensors, so the difference in recall does not measure the value of CV data relative to loops. The comparison shows that unresolved exposure was small on these two loop networks and large in this Wejo sample, and that it is a property of the observation process.

\paragraph{Limitations.}
The Wejo data cover one city and about one month; the test read spans \WWeekdays{} weekday-equivalents with \WOppTotal{} warnable onsets, and the four folds share calendar structure and corridors. No outside detector record covers the corridors, so retention is measured against the full Wejo sample, not against ground truth. The scores were stored only at eligible origins, so the number of alerts a deployed policy would issue at unresolved origins could not be counted. The thinning and design analyses were designed after the test reads. State-dependent loss was simulated by thinning; whether real fleet loss depends on traffic state was not measured. The retention and precision values summarise 20 simulation seeds without seed-level uncertainty. The loop simulations assume independent per-journey errors and Poisson counts, and the planted Wejo onsets are sharper than real ones. Map matching assigns points to motorway carriageways within 30 m and \ang{45}; parallel frontage roads may contribute some journeys. The neural architectures and hyperparameters were taken from the loop benchmarks, so better CV-specific models may exist. None of the label-construction results depends on a warning model.

\section{Conclusions}
\label{sec:conclusion}

In the El Paso Wejo sample, \WUnresPooled{} of history-eligible warning origins lacked the complete outcome needed for scoring, and \WOppTotal{} of \WOnsetsTest{} constructed test onsets had an eligible warning opportunity. Controlled thinning showed that both the availability of observations and the re-estimation of speeds changed the reference labels, and three pre-registered corrections failed. Warning recall against probe-derived labels therefore describes a selected set of events, not verified performance against all physical congestion onsets. It should be reported with the constructed and warnable event counts, the unresolved exposure, the eligibility and cooldown rules, the realised false-alarm rates and the sensitivity to label construction.

\section*{Author Contributions}
The authors confirm contribution to the paper as follows: study conception and design, data processing, analysis and interpretation of results, and draft manuscript preparation: M.Z. Islam; supervision and manuscript review and editing: R. Ke. All authors reviewed the results and approved the final version of the manuscript.

\section*{Declaration of Conflicting Interests}
The authors declared no potential conflicts of interest with respect to the research, authorship, and/or publication of this article.

\section*{Funding}
The authors received no financial support for the research, authorship, and/or publication of this article.

\section*{Data Accessibility Statement}
The Wejo connected-vehicle journey data are proprietary and were used under licence. The processed Wejo data that support the findings are available from the corresponding author on reasonable request, subject to the licence terms. The code, preregistration records and derived results are also available from the corresponding author on request. METR-LA and PEMS-BAY are public \citep{li2018dcrnn}.

\section*{Use of Generative AI}
The authors used generative AI tools (Claude, Anthropic; GPT-6.3, OpenAI) to assist with parts of the analysis code and with language polishing of the manuscript. The authors reviewed all outputs and take full responsibility for the content.

\printbibliography

\appendix
\renewcommand{\thetable}{S\arabic{table}}
\setcounter{table}{0}
\section{Appendix A. Protocol Details and Deviations}
\label{app:protocol}
\begin{itemize}
\item \textbf{Deviation 1.} A guard against zero training loss on folds with very few onsets.
\item \textbf{Deviation 2.} Score caching in batches of 64 to fit memory; no change to scores.
\item \textbf{Deviation 3.} A larger policy slice, so that it holds enough onsets for threshold selection.
\item \textbf{Deviation 4.} Fold cuts placed on valid weekday cells, with a policy share of 0.25, because policy slices otherwise fell on weekends.
\item \textbf{Deviation 5.} An identity calibration fallback for fold 2, whose calibration slice contained no onsets at the 15-min horizon; the direct head's recall is unchanged because its calibration is monotone.
\end{itemize}
All deviations were hashed before the Wejo test read. The thinning analyses initially used rows $[0, 6672)$, which precede fold 1's test window but contain \WBoundary{} onsets inside the earlier fold 2--4 test windows; the primary analyses were moved to rows before every test window (\WOnsetsDev{} onsets), and the earlier rows (\SensRef{} onsets) were kept only as an untabulated sensitivity check.

The development tests on observability prediction and correction were each pre-registered on development rows, with the preregistration hashed (SHA-256) before its validation runs: the per-onset observability check and survival weighting with a label-change model (\texttt{c87fe81d}), count-aware hidden Markov labels (\texttt{cb481ffe}) and count pooling (\texttt{705f9cf6}). Each test stopped at its pre-registered failure; no rule was changed after a result was seen. The pooling rule was taken from a comparator in the hidden Markov test, and the 0.80 precision bar was set from a planning estimate of about 0.87 that proved wrong once all seed--detector units were counted. The retention--precision analysis (Table~\ref{tab:frontier}) was computed after the pooling test failed and is descriptive. The language-model backbone test (Appendix B) was pre-registered with its pass rule and hashed before training (\texttt{eb977b60}).

\section{Appendix B. Language-Model Backbone Test}
\label{app:llm}
We tested whether language pretraining improves the loop warnings. Following ST-LLM \citep{liu2024stllm}, each detector became one token built from its last hour of speeds and validity flags, its time of day, its day of week and a learned detector embedding. The tokens passed through the first six blocks of GPT-2 small \citep[124M parameters;][]{radford2019gpt2} with full attention across detectors, and the output fed the same speed head, calibration and warning score as the other backbones. As in ST-LLM, the attention and feed-forward weights of the first four blocks and the feed-forward weights of the last two were frozen. Two controls used the same module with random weights: one kept the frozen mask, the other trained every parameter. The pass rule was a seed-mean recall gain of at least 0.05 over GWN with no seed below the GWN mean, and a gain over each random-weight control in every seed, averaging at least 0.03. The test used METR-LA development data only (policy slice, cross-fitted thresholds, 279 onsets); PEMS-BAY was to follow only after a pass.

The pretrained backbone warned 0.318 of onsets on average over three seeds, against 0.332 for both random-weight controls and 0.327 for GWN (Table~\ref{tab:llm}). The four seed means differ by at most 0.014, about four onsets. The rule failed, so PEMS-BAY was not run and no test predictions were made. This agrees with \citet{tan2024lm}, who found for forecasting that pretrained language models did no better than the same architectures trained from scratch.

\begin{table}[h]
\centering
\caption{Language-model backbone test on METR-LA development data: recall under thresholds chosen against a target of \Budget{} false alarms per sensor-day, cross-fitted on the policy slice (279 onsets). The GWN row uses the existing development runs, scored by the same code.}
\label{tab:llm}
\footnotesize
\begin{tabular}{lcccc}
\toprule
Backbone & Seed 17 & Seed 29 & Seed 43 & Mean\\
\midrule
GPT-2, pretrained weights & 0.333 & 0.283 & 0.337 & 0.318\\
GPT-2 module, random weights, same frozen mask & 0.344 & 0.319 & 0.333 & 0.332\\
GPT-2 module, random weights, all trained & 0.333 & 0.305 & 0.358 & 0.332\\
GWN & 0.348 & 0.280 & 0.355 & 0.327\\

\bottomrule
\end{tabular}
\end{table}

\section{Appendix C. Additional Tables}
\label{app:tables}

\begin{table}[h]
\centering
\caption{All frozen policies on the single test read. Recall of warnable onsets; realised false alarms (FA) per observable sensor-day against a calibration target of \Budget. Loop neural rows: range over 3 seeds, with no interval around the range; per-seed intervals are shown in Figure~\ref{fig:tradeoff}. Wejo neural rows: hit and false-alarm counts averaged over 5 seeds before the ratio; the last column gives the per-seed range. $^\dagger$Realised FA above the target in at least one seed.}
\label{tab:operational}
\footnotesize
\resizebox{\textwidth}{!}{%
\begin{tabular}{lccccc}
\toprule
Policy & Recall & 95\% CI & FA/sensor-day & 95\% CI & Recall, lead $\ge$ 15 min\\
\midrule
\multicolumn{6}{l}{\textit{METR-LA} (1248 onsets with a warning opportunity)}\\
\quad GWN (3 seeds) & 0.291--0.323 &  & 0.108--0.121$^\dagger$ &  & 0.139--0.164\\
\quad STID (3 seeds) & 0.226--0.244 &  & 0.096--0.111$^\dagger$ &  & 0.127--0.137\\
\quad TCN (3 seeds) & 0.125--0.136 &  & 0.096--0.099 &  & 0.056--0.062\\
\quad Profile & 0.172 & [0.140, 0.209] & 0.129$^\dagger$ & [0.095, 0.167] & 0.119\\
\quad Historical & 0.100 & [0.072, 0.122] & 0.108$^\dagger$ & [0.085, 0.133] & 0.068\\
\quad Logistic & 0.054 & [0.044, 0.062] & 0.097 & [0.076, 0.119] & 0.019\\
\quad Persistence & 0.000 & [0.000, 0.000] & 0.000 & [0.000, 0.000] & 0.000\\
\addlinespace
\multicolumn{6}{l}{\textit{PEMS-BAY} (1299 onsets with a warning opportunity)}\\
\quad GWN (3 seeds) & 0.368--0.391 &  & 0.088--0.097 &  & 0.244--0.250\\
\quad STID (3 seeds) & 0.384--0.392 &  & 0.094--0.099 &  & 0.246--0.252\\
\quad TCN (3 seeds) & 0.286--0.293 &  & 0.095--0.099 &  & 0.156--0.162\\
\quad Profile & 0.199 & [0.170, 0.228] & 0.159$^\dagger$ & [0.112, 0.215] & 0.152\\
\quad Historical & 0.125 & [0.105, 0.148] & 0.123$^\dagger$ & [0.111, 0.135] & 0.097\\
\quad Logistic & 0.192 & [0.170, 0.212] & 0.080 & [0.063, 0.100] & 0.097\\
\quad Persistence & 0.059 & [0.048, 0.068] & 0.083 & [0.067, 0.099] & 0.031\\
\addlinespace
\multicolumn{6}{l}{\textit{Wejo} (193 onsets with a warning opportunity)}\\
\quad GWN (5 seeds) & 0.122 & [0.092, 0.168] & 0.086 & [0.075, 0.100] & 0.041--0.062\\
\quad GWN-CV (5 seeds) & 0.106 & [0.071, 0.155] & 0.065 & [0.046, 0.084] & 0.036--0.083\\
\quad STID (5 seeds) & 0.090 & [0.060, 0.126] & 0.058 & [0.043, 0.076] & 0.052--0.083\\
\quad TCN (5 seeds) & 0.041 & [0.022, 0.067] & 0.065 & [0.048, 0.082] & 0.016--0.041\\
\quad GBM (+CV, demand) & 0.083 & [0.056, 0.119] & 0.090 & [0.076, 0.109] & 0.031\\
\quad GBM (+CV channels) & 0.062 & [0.031, 0.095] & 0.074 & [0.048, 0.102] & 0.036\\
\quad GBM (speed) & 0.041 & [0.010, 0.079] & 0.052 & [0.029, 0.075] & 0.021\\
\quad Profile & 0.073 & [0.024, 0.122] & 0.057 & [0.029, 0.088] & 0.057\\
\quad Historical & 0.062 & [0.035, 0.092] & 0.064 & [0.045, 0.085] & 0.041\\
\quad Logistic & 0.005 & [0.000, 0.015] & 0.011 & [0.001, 0.027] & 0.005\\
\quad Persistence & 0.005 & [0.000, 0.018] & 0.027 & [0.013, 0.045] & 0.000\\

\bottomrule
\end{tabular}}
\end{table}

\begin{table}[h]
\centering
\caption{Scorable alarms on the Wejo test read (412 detectors) under the frozen thresholds in the retrospective evaluation, per weekday-equivalent (\WWeekdays{} weekday-equivalents in the \WDays-day span); alarms that a history-only policy might issue at unresolved origins are not included. Linked: share of alerts within 2 km and 15 min of another alert on the same carriageway; notifications: single-linkage clusters of linked alerts.}
\label{tab:workload}
\footnotesize
\begin{tabular}{lcccc}
\toprule
Policy & Alerts/day & False alerts/day & Linked share & Notifications/day\\
\midrule
GWN (5 seeds) & 12.9 & 10.8 & 0.31 & 10.7\\
GWN-CV (5 seeds) & 10.0 & 8.2 & 0.32 & 8.2\\
STID (5 seeds) & 8.9 & 7.3 & 0.36 & 7.0\\
TCN (5 seeds) & 8.9 & 8.2 & 0.39 & 6.9\\
GBM (+CV, demand) & 12.8 & 11.3 & 0.16 & 11.7\\
GBM (+CV channels) & 10.4 & 9.3 & 0.08 & 9.9\\
GBM (speed) & 7.3 & 6.6 & 0.12 & 6.8\\
Profile & 8.5 & 7.2 & 0.51 & 5.8\\
Historical & 9.2 & 8.1 & 0.41 & 7.3\\
Logistic & 1.5 & 1.4 & 0.24 & 1.4\\
Persistence & 3.5 & 3.4 & 0.00 & 3.5\\

\bottomrule
\end{tabular}
\end{table}

\begin{table}[h]
\centering
\caption{Paired event-level accounting of thinning (development rows, \ThinRef{} reference onsets, mean $\pm$ SD over 10 draws).}
\label{tab:paired}
\footnotesize
\resizebox{\textwidth}{!}{%
\begin{tabular}{lcccccc}
\toprule
Setting & Valid share & Retained both & Lost mask, recovered native & Kept mask, lost native & Lost both & Unmatched new\\
\midrule
random 50\% & 0.522 & 178.8 $\pm$ 2.1 & 0.4 & 38.1 $\pm$ 3.8 & 47.7 $\pm$ 3.8 & 38.8\\
random 47\% (matched) & 0.501 & 170.9 $\pm$ 2.2 & 0.8 & 37.7 $\pm$ 4.3 & 55.6 $\pm$ 4.6 & 38.0\\
clustered 50\% & 0.501 & 164.6 $\pm$ 8.4 & 1.2 & 38.5 $\pm$ 4.5 & 60.7 $\pm$ 8.6 & 43.2\\
random 25\% & 0.298 & 73.2 $\pm$ 7.5 & 1.6 & 23.8 $\pm$ 4.2 & 166.4 $\pm$ 5.7 & 22.5\\
clustered 25\% & 0.291 & 69.0 $\pm$ 12.6 & 1.2 & 21.8 $\pm$ 5.7 & 173.0 $\pm$ 12.6 & 25.7\\
random 13\% (matched) & 0.119 & 4.4 $\pm$ 1.8 & 0.6 & 3.3 $\pm$ 1.6 & 256.7 $\pm$ 2.9 & 2.1\\
clustered 10\% & 0.119 & 17.5 $\pm$ 6.1 & 0.7 & 6.0 $\pm$ 2.4 & 240.8 $\pm$ 6.4 & 6.8\\
random 10\% & 0.081 & 0.8 $\pm$ 0.8 & 0.1 & 1.1 $\pm$ 1.0 & 263.0 $\pm$ 1.2 & 0.4\\

\bottomrule
\end{tabular}}
\end{table}

\begin{table}[h]
\centering
\caption{Minimum-journey rule $m$ under random thinning (mean over draws).}
\label{tab:mthreshold}
\footnotesize
\resizebox{\textwidth}{!}{%
\begin{tabular}{lcccccc}
\toprule
Retention & $m$ & Valid share & Retained both & Kept mask, lost native & Lost both & Unmatched new\\
\midrule
50\% & 2 & 0.658 & 198.2 & 44.2 & 22.2 & 53.8\\
50\% & 3 & 0.522 & 178.8 & 38.1 & 47.7 & 38.8\\
50\% & 4 & 0.414 & 153.0 & 31.2 & 79.8 & 26.8\\
25\% & 2 & 0.452 & 114.0 & 38.4 & 109.6 & 47.0\\
25\% & 3 & 0.298 & 73.2 & 23.8 & 166.4 & 22.5\\
25\% & 4 & 0.194 & 39.0 & 13.8 & 211.2 & 9.2\\

\bottomrule
\end{tabular}}
\end{table}

\begin{table}[h]
\centering
\caption{Spearman correlation (onset-bootstrap 95\% CI) between per-onset retention and retrospective covariates, and retention by tercile of journeys before onset.}
\label{tab:explain}
\footnotesize
\resizebox{\textwidth}{!}{%
\begin{tabular}{llcccc}
\toprule
Thinning & Labels & Journeys before & Duration & Minimum speed & Tercile retention (low/mid/high)\\
\midrule
random 50\% & mask only & 0.77 [0.71, 0.82] & $-$0.19 [$-$0.32, $-$0.06] & 0.24 [0.12, 0.36] & 0.53 / 0.91 / 1.00\\
random 50\% & native & 0.54 [0.44, 0.63] & $-$0.10 [$-$0.22, 0.03] & $-$0.12 [$-$0.24, 0.02] & 0.44 / 0.73 / 0.84\\
random 25\% & mask only & 0.81 [0.77, 0.85] & $-$0.28 [$-$0.39, $-$0.16] & 0.21 [0.09, 0.33] & 0.05 / 0.29 / 0.71\\
random 25\% & native & 0.75 [0.70, 0.80] & $-$0.20 [$-$0.31, $-$0.07] & 0.06 [$-$0.06, 0.18] & 0.04 / 0.23 / 0.54\\
clustered 50\% & mask only & 0.74 [0.68, 0.79] & $-$0.20 [$-$0.32, $-$0.07] & 0.24 [0.12, 0.35] & 0.51 / 0.83 / 0.94\\
clustered 50\% & native & 0.53 [0.42, 0.62] & $-$0.09 [$-$0.22, 0.04] & $-$0.08 [$-$0.20, 0.05] & 0.43 / 0.64 / 0.79\\
clustered 25\% & mask only & 0.65 [0.58, 0.72] & $-$0.21 [$-$0.33, $-$0.09] & 0.27 [0.16, 0.39] & 0.18 / 0.31 / 0.51\\
clustered 25\% & native & 0.55 [0.45, 0.63] & $-$0.15 [$-$0.27, $-$0.03] & 0.09 [$-$0.03, 0.21] & 0.14 / 0.24 / 0.40\\

\bottomrule
\end{tabular}}
\end{table}

\begin{table}[h]
\centering
\caption{Bottleneck ranking stability (Spearman over segments with at least one onset; top-10 overlap; mean $\pm$ SD over 10 draws).}
\label{tab:ranking}
\footnotesize
\begin{tabular}{lccc}
\toprule
Comparison & Spearman (native) & Top-10 (native) & Top-10 (mask only)\\
\midrule
random 50\% vs full & 0.79 $\pm$ 0.02 & 0.87 $\pm$ 0.05 & 0.88 $\pm$ 0.04\\
clustered 50\% vs full & 0.74 $\pm$ 0.06 & 0.82 $\pm$ 0.06 & 0.83 $\pm$ 0.05\\
random 25\% vs full & 0.50 $\pm$ 0.05 & 0.61 $\pm$ 0.03 & 0.65 $\pm$ 0.07\\
clustered 25\% vs full & 0.34 $\pm$ 0.12 & 0.37 $\pm$ 0.20 & 0.45 $\pm$ 0.24\\
journey half 0 vs half 1 & 0.77 & 0.90 & --\\

\bottomrule
\end{tabular}
\end{table}

\end{document}